\documentclass[twocolumn]{aastex631}

\shorttitle{A compact Continuum source in UX Tau A}
\shortauthors{Rodríguez S., M., et al.\ }

\usepackage[utf8]{inputenc}

\usepackage{comment}
\usepackage{textcomp}

\begin{document}

\title{A Compact Continuum Source Inside the UX Tau A Cavity}

\author[0009-0001-0370-4922]{Marie M. Rodríguez S.}
\affiliation{Departamento de Astronom\'ia, Universidad de Chile, Camino El Observatorio 1515, Las Condes, Santiago, Chile}

\author[0000-0002-1199-9564]{Laura M. P\'erez}
\affiliation{Departamento de Astronom\'ia, Universidad de Chile, Camino El Observatorio 1515, Las Condes, Santiago, Chile}

\author[0000-0002-7695-7605]{Myriam Benisty}
\affiliation{Max-Planck-Institut für Astronomie, Königstuhl 17, 69117 Heidelberg, Germany}

\author[0000-0003-2253-2270]{Sean M. Andrews}
\affiliation{Center for Astrophysics | Harvard \& Smithsonian, 60 Garden Street, Cambridge, MA 02138, USA}

\author[0000-0001-7258-770X]{Jaehan Bae}
\affiliation{Department of Astronomy, University of Florida, Gainesville, FL 32611, USA}

\author[0000-0003-2251-0602]{John M. Carpenter}
\affiliation{Joint ALMA Observatory, Alonso de Córdova 3107, Vitacura, Santiago, Chile}

\author[0000-0003-4689-2684]{Stefano Facchini}
\affiliation{Dipartimento di Fisica, Università degli Studi di Milano, Via Celoria 16, 20133 Milano, Italy}

\author[0000-0002-9298-3029]{Mario Flock}
\affiliation{Max-Planck-Institut für Astronomie, Königstuhl 17, 69117 Heidelberg, Germany}

\author[0000-0003-4784-3040]{Viviana V. Guzmán}
\affiliation{Institute of Astrophysics, Pontificia Universidad Cat\'olica de Chile, Av.~Vicu\~na Mackenna 4860, 7820436 Macul, Santiago, Chile}
\affiliation{Millennium Nucleus on Young Exoplanets and their Moons (YEMS), Chile}

\author[0000-0003-1859-3070]{Leonardo Testi}
\affiliation{Dipartimento di Fisica e Astronomia, Università di Bologna, Via Gobetti 93/2, 40129 Bologna, Italy}

\correspondingauthor{Marie M. Rodríguez S.}
\email{mrodrigu@das.uchile.cl}


\begin{abstract}
Large millimeter cavities in transition disks provide a clear setting in which to test how companions reshape the distribution of dust and gas. 
We present ALMA Band~6 observations at 70\,mas resolution ($\sim$10 au) of the transition disk UX~Tau~A that reveal a compact continuum source inside its central cavity, with a peak signal-to-noise ratio of $\sim6.2$ and bounded by a bright dust ring at $36$~au ($0\farcs25$). 
Kinematic modeling of the $^{12}$CO ($J{=}2$--1) emission shows that the compact continuum source is offset from the disk dynamical center, at a projected separation of $\rho = 0\farcs041 \pm 0\farcs005$ ($5.8 \pm 0.7$~au; PA~$\approx301^\circ$), corresponding to a deprojected orbital radius of $\sim7$~au if the source is coplanar with the disk.
A comprehensive suite of imaging tests shows that this source persists across weighting schemes and self-calibration stages, and tentatively connects to the outer ring through a faint spur.
Modeling of the continuum visibilities reproduces the axisymmetric ring and
leaves significant positive residuals at the location of the offset continuum source, while only marginally accounting for the spur-like feature. Assuming optically thin emission, {a constant dust opacity and temperature,} the flux of the compact source corresponds to an inferred dust mass of $\sim0.03\,M_\oplus$, comparable to circumplanetary-disk mass estimates in PDS~70. The compact, non-axisymmetric inner emission, together with existing constraints on stellar companions, makes UX~Tau~A a promising target to probe ongoing planet--disk interaction within its inner cavity.
\end{abstract}


\section{Introduction}

{Transition disks (TDs) host large inner cavities in the millimeter continuum and are particularly well suited to studies of planet--disk interaction \citep[e.g.,][]{espaillat2014,Ercolano2017,Pinilla2018b,Andrews2020}.
Compact emission inside TD cavities has been associated with a variety of phenomena, including thermal dust emission from inner disks (e.g., \citealt{espaillat2014}), free--free emission associated with ionized jets or disk winds (e.g., \citealt{rota2024}), and circumplanetary material associated with embedded protoplanets
(e.g., \citealt{Isella2019,benisty2021}).} In particular, embedded protoplanets are expected to perturb the surrounding gas and generate localized pressure maxima capable of trapping millimeter-sized grains. Such dust concentrations, as well as circumplanetary disks (CPDs) formed within the planet's Hill sphere, may produce compact millimeter continuum emission inside otherwise depleted cavities. 

The best-studied example is the TD system PDS~70, where two accreting protoplanets (PDS~70~b and c) have been directly detected in the near-infrared \citep{Keppler_ea_2018,haffert2019}, and were associated millimeter emission consistent with circumplanetary material has been reported \citep{Isella2019,benisty2021}. These observations provide an empirical link between localized dust concentrations inside cavities and ongoing planet formation, motivating similar searches in other TD systems. Recent discoveries of planet–disk systems such as WISPIT~2, which hosts directly imaged planets within a disk that exhibits a millimeter cavity and multiple ring-like substructures \citep[e.g.,][]{vanCapelleveen2025,Close2025,Facchini2026}, further highlight the diversity and complexity of disk morphologies associated with young planetary systems. However, robust millimeter detections of circumplanetary material remain extremely rare. PDS~70c remains the clearest example of compact millimeter emission associated with a confirmed protoplanet \citep{Isella2019,benisty2021}, {although the origin of this emission remains under investigation, with interpretations including free--free emission from an accretion shock \citep{DominguezJamett2025} and thermal dust emission from an optically thick ring within the CPD \citep{Shibaike2026}.}

{The target of this study,} UX~Tau~A, is a transition disk system around a young ($\sim$1--3~Myr) K-type T~Tauri star in the Taurus
star-forming region at a distance of 141~pc \citep{BailerJones2021}. It is the primary component of a hierarchical multiple system consisting of the nearby companion UX~Tau~C at $\sim$380 au, and the wider UX~Tau~B binary at $\sim$840 au \citep{duchene1999,correia2006,Menard2020}. {Previous ALMA CO observations yield a dynamical  stellar mass for UX~Tau~A of $M_\star = 1.4 \pm 0.6\,M_\odot$ \citep{Zapata2020}.} Its disk has a prominent millimeter
cavity, with an outer dust ring peaking at $\sim36$~au in the continuum
\citep{Andrews2011}. Infrared interferometry reveals a strong inner/outer-disk
misalignment \citep{bohn2022}, and infrared variability is suggestive of a
precessing inner disk \citep{espaillat2024}. {Together, these features are consistent with dynamical shaping by a companion at small separations. ALMA studies of the wider system indicate that tidal interactions with the UX~Tau~C companion may further perturb the outer disk and cavity \citep{Menard2020}, highlighting the dynamically active nature of the system.}
UX~Tau~A therefore represents a particularly compelling case within this context: its large millimeter cavity, inner–outer disk misalignment, and signatures of dynamical variability make it an ideal target to explore the inner regions of transition disks at sub–10~au scales.



In this Letter, we report the discovery of a compact millimeter source inside the UX~Tau~A cavity. If this feature is confirmed to trace circumplanetary material, it would add to the small sample of circumplanetary disk candidates detected in the millimeter continuum and provide a valuable laboratory for studying planet--disk interactions within transition-disk cavities. In Section~\ref{sec:obs} we present the observations, and in Section~\ref{sec:results} we assess the detection and characterize its properties. Finally, in Section~\ref{sec:disc} we discuss the nature of the compact source in the context of UX~Tau~A and other planet-hosting disks, and in Section~\ref{sec:conclusions} we summarize our conclusions.


\section{Observations and Imaging}\label{sec:obs}
We obtained ALMA Band~6 ($\lambda=1.3$ mm) obser\-vations of UX\,Tau\,A in Cycle~8 (PID 2021.1.00994.S), in the context of a broader effort to characterize transition disks substructures in the Taurus star-forming region. For a proper characterization of this system, we observed it in three 12-m array configurations:
compact (SB; C43--3), intermediate (MB; C43--6), and extended (LB; C43--8), covering projected baselines from
247~m up to $\sim$8~km. These observations provide a total on-source integration time of $\sim3700$~s ($\sim62$~min) across four execution blocks, two for LB observations and one for SB and MB each.
Typical Band~6 observing conditions were achieved (PWV $\lesssim 1.2$~mm). 
The correlator setup comprised four spectral windows centered at 230.54, 232.60, 244.99, and 246.91~GHz. The $^{12}$CO ($J{=}2$--1) line was observed in one SPW centered at 230.538~GHz, while the remaining three SPWs were devoted to continuum, providing a total effective bandwidth of 6.94~GHz. 



Calibration followed the standard ALMA pipeline in \texttt{CASA}~v5.6.1 \citep{CASA2022}. Iterative phase self-calibration was performed, with array configurations being progressively concatenated (SB $\rightarrow$ SB+MB $\rightarrow$ SB+MB+LB). For the full SB+MB+LB dataset, three rounds of phase-only self-calibration were performed with progressively shorter solution intervals of \texttt{inf}, 55~s, and the integration time (6~s), which improved the final image peak signal-to-noise ratio (S/N) from $\sim140$ to $\sim170$. Amplitude self-calibration was tested but not adopted, as it slightly degraded the high-resolution image quality by increasing visibility scatter and reducing the dynamic range. {Additional details of the self-calibration sequence are presented in Appendix~\ref{app:selfcal}.}

\begin{figure*}[t]
\centering
\gridline{
  \fig{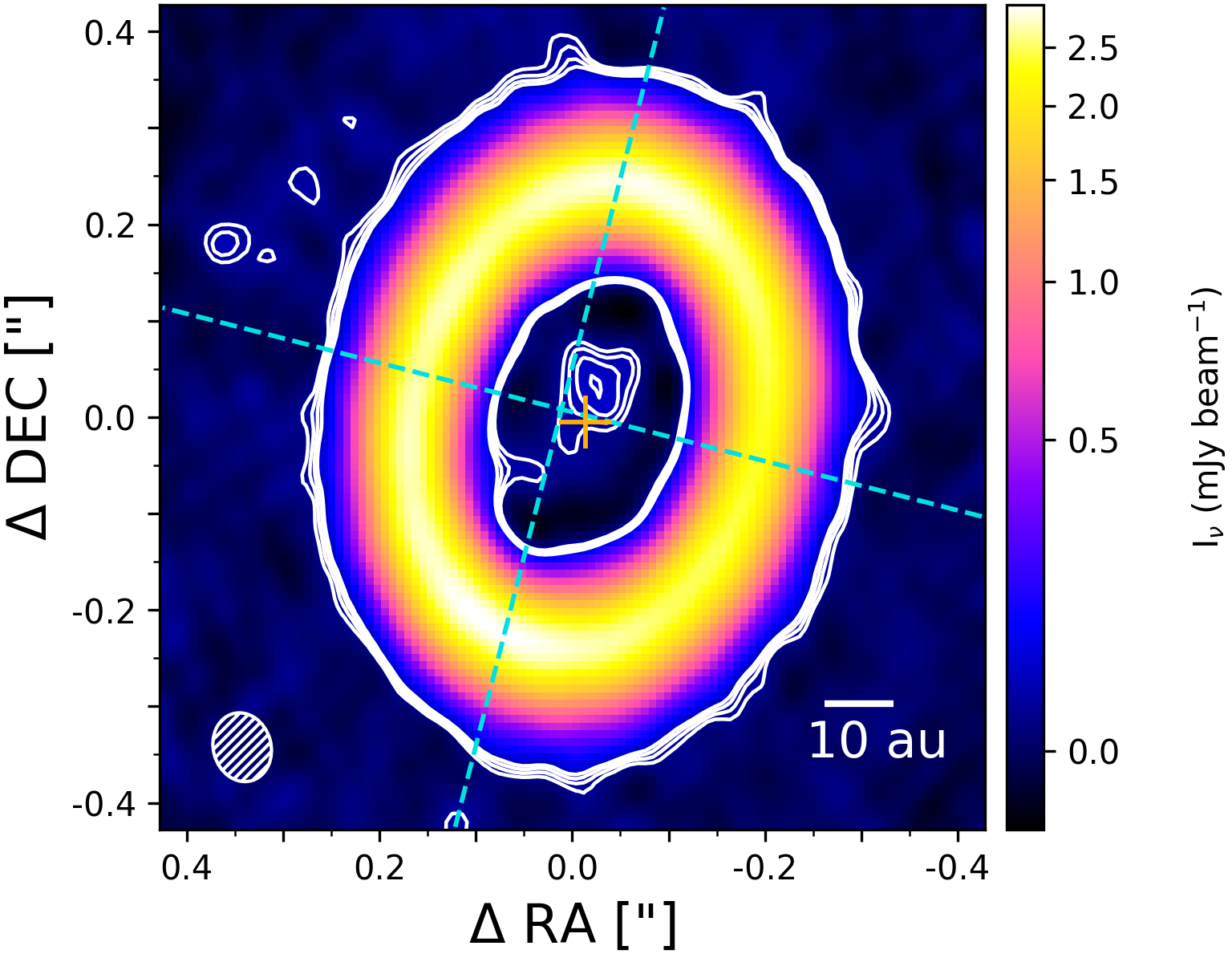}{0.48\textwidth}{}
  \fig{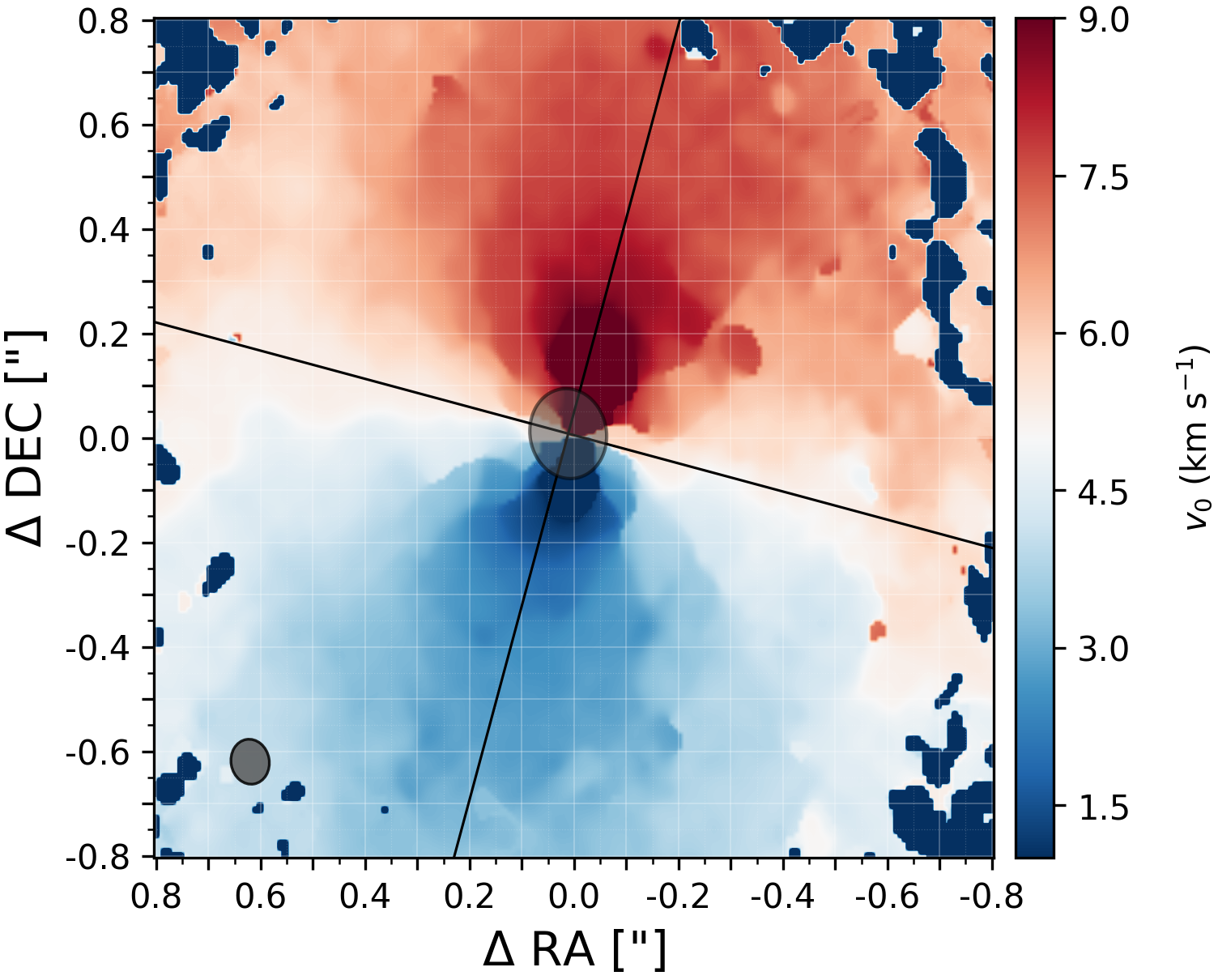}{0.48\textwidth}{}
}
\caption{
Left: ALMA Band~6 continuum map of UX~Tau~A showing a bright outer dust ring and a compact continuum source inside the cavity, peaking at S/N~$\approx6.2$.
The gold cross indicates the continuum centroid inferred from \texttt{frank} (Section~\ref{sec:frank}), while the dashed cyan lines indicate the disk orientation and their intersection marks the dynamical center inferred from the CO kinematic fit (Section~\ref{sec:eddy}).
Contours are drawn from 3 to 6$\sigma$ in steps of 1$\sigma = 17.4~\mu$Jy beam$^{-1}$.
The hatched ellipse in the lower-left corner shows the $0\farcs072\times0\farcs060$ synthesized beam.
Right: $^{12}$CO ($J{=}2$--1) first-moment ($v_0$) map, showing the large-scale Keplerian rotation pattern of the disk.
Note that a larger field of view is displayed since the CO emission extends beyond the dust continuum.
The black lines indicate the disk orientation and their intersection marks the dynamical center, both inferred from the CO kinematic fit.
The gray ellipse at the disk center shows the inner region excluded from the kinematic fit.
The gray ellipse in the lower-left corner shows the $0\farcs086\times0\farcs073$ synthesized beam.
}
\label{fig:cont_m1}
\end{figure*}

Final continuum imaging was performed with CASA \texttt{tclean}, using multiscale deconvolution with scales of 0, 9, and 36 pixels (with a pixel size of 8~mas) and an elliptical mask enclosing the ring and cavity. 
{We explored a range of Briggs weighting parameters, with \texttt{robust} values of 0.0, 0.3, 0.5, and 1.0, to assess the dependence of the continuum morphology with different angular resolution and surface-brightness sensitivity. Details of these imaging tests are presented in Appendix~\ref{app:robustness} and discussed in Section~\ref{sec:compact}.} {We adopt the \texttt{robust}=0.5 image as our fiducial continuum map (Figure~\ref{fig:cont_m1}, left), since it provides a compromise between angular resolution and sensitivity. With a synthesized beam of $0\farcs072\times0\farcs060$ ($10.2 \times 8.7$~au), the disk cavity and compact inner emission are resolved with an RMS sensitivity of $17.4~\mu$Jy\,beam$^{-1}$.}

For imaging the $^{12}$CO ($J{=}2$--1) line, we first subtracted the continuum emission in the $uv$ domain using CASA's \texttt{uvcontsub}, fitting a first-order polynomial to line-free channels surrounding the line. Line-only visibilities were then imaged with \texttt{tclean}, using Briggs weighting with \texttt{robust}=0.8 and multiscale deconvolution to produce a CO spectral cube. The final $^{12}$CO cube has a channel spacing of $\Delta v = 0.635$~km\,s$^{-1}$ and a synthesized beam of $0\farcs086\times0\farcs073$ ($12.2\times10.3$~au).

A gallery of $^{12}$CO ($J{=}2$--1) channel maps is presented in Figure~\ref{fig:channels}. Velocity-integrated ($M_0$) and intensity-weighted first-moment ($v_0$) maps were computed using \texttt{bettermoments} \citep{bm}. The $v_0$ map was generated using the intensity-weighted first-moment method applying the mask used for cleaning, adopting a 2$\sigma$ clip and retaining channels from $-3.01$ to $14.13$~km\,s$^{-1}$, which cover the line emission. We also generated zeroth-moment and quadratic peak-velocity maps for comparison. {The $^{12}$CO emission is spatially extended across the disk, and the first-moment map displays a clear, ordered blue--red velocity gradient consistent with disk rotation (Figure~\ref{fig:cont_m1}, right). This large-scale velocity pattern provides the basis for the kinematic modeling presented in Section~\ref{sec:eddy}.}

\section{Results}\label{sec:results}


\subsection{{Continuum emission and compact source}}
\label{sec:compact}

The Band~6 continuum emission from UX~Tau~A (Fig.~\ref{fig:cont_m1}, left)
shows a bright outer dust ring enclosing a central cavity. {Within the
cavity, there is a localized compact source northwest of the disk center.}
The peak intensity of this source is $109 \pm 17~\mu$Jy\,beam$^{-1}$
(S/N~$\approx6.2$) in the $0\farcs072$ resolution image. {A two-dimensional
Gaussian fit with freely varying source dimensions did not provide a stable
constraint on the source size. We therefore characterize the flux density
using a beam-constrained Gaussian fit, fixing the FWHM major and minor axes
and position angle to those of the synthesized beam
($0\farcs072\times0\farcs060$, PA $=15.4^\circ$). Because the source
dimensions are fixed in this fit, it does not provide an independent
measurement of the intrinsic source size. The resulting} integrated flux
density is $132 \pm 31~\mu$Jy, where the quoted uncertainty includes the
statistical fit uncertainty and a 5\% absolute Band~6 flux calibration
uncertainty added in quadrature.

{A critical question is whether the inner compact millimeter emission
could arise from deconvolution artifacts associated with the bright dust ring,
since it is detected at modest S/N and lies inside a bright ring. To assess the
robustness of the continuum morphology, we check the grid of continuum images
spanning Briggs \texttt{robust} parameters between $0.0$ and $1.0$ described in Section~\ref{sec:obs}). This approach
follows the spirit of the multi-setup imaging tests applied to compact cavity
emission in PDS~70 \citep{benisty2021}.}
The UX~Tau~A inner emission is consistently recovered within the cavity across
all imaging trials where the cavity is spatially resolved
(Figure~\ref{fig:robustseq}), with the compact continuum emission confined to
the same azimuthal sector. As expected, the S/N of the compact source increases
monotonically with increasing beam size, from S/N$\sim4$ at an equivalent beam
size of 46~mas to S/N$\sim12$ for a $81$~mas beam
(Table~\ref{tab:robust}). 
{As seen in Figure~\ref{fig:peak_vs_beam}, for equivalent beam sizes between $46$ and
66~mas, the measured peak intensity remains consistent within uncertainties, but at the largest beam size of $81$~mas, the peak intensity increases to $190 \pm 17~\mu$Jy\,beam$^{-1}$. This is consistent with increased
blending of the compact emission with surrounding low-surface-brightness
cavity emission.}

The persistence of the emission across the full range of imaging weights
indicates that the compact feature is not tied to a specific imaging
configuration, supporting its interpretation as a real localized source within
the cavity. A deconvolution artifact or unstable side-lobe pattern
would not be expected to maintain a consistent spatial location across a broad
range of imaging parameters. Although the images are derived from the same
visibility dataset and are therefore not independent, the detection across
Briggs weighting schemes suggests that it is not strongly sensitive to the
adopted imaging choices, consistent with the recovery of compact cavity
emission in systems such as PDS~70~c \citep{benisty2021}. However,
distinguishing between possible physical emission mechanisms (e.g., dust or
free--free emission) requires additional constraints, such as multi-wavelength
and/or multi-epoch observations.

Beyond the compact peak itself, the imaging trials reveal additional low-surface-brightness structure. In lower-resolution (higher \texttt{robust}) images, the emission appears more extended and tentatively connects to a faint spur emerging from the inner edge of the outer ring, resembling a possible dust bridge across the cavity (Fig.~\ref{fig:robustseq}). However, the increased prominence of this structure at lower angular resolution may result from improved surface-brightness sensitivity and blending with surrounding emission. Therefore, while the images suggest the presence of additional low-surface-brightness emission within the cavity, its morphology and physical association with the compact source remain uncertain.

\subsection{{Axisymmetric continuum modeling}}
\label{sec:frank}

{To characterize the underlying axi-symmetric continuum structure and assess whether the cavity emission can be reproduced by an azimuthally symmetric brightness distribution, we model the continuum visibilities using \texttt{frank} \citep{frank}, which} reconstructs an azimuthally averaged radial brightness profile directly from the deprojected visibilities under the assumption of intrinsic axisymmetry.

Using \texttt{frank}'s \texttt{FitGeometryGaussian} routine we obtain a disk geometry of $i = 41\fdg96$ and ${\rm PA} = 166\fdg30$. The visibilities are re-centered by minimizing their imaginary component, yielding phase-center offsets of $\Delta{\rm RA} = -14.2$~mas and $\Delta{\rm Dec} = -5.1$~mas relative to the phase center; these offsets define the continuum centroid indicated by
the gold cross in Figure~\ref{fig:cont_m1} and are
adopted for the subsequent visibility deprojection. {We then use \texttt{frank} to reconstruct the radial brightness profile out to $R_{\rm max}=1\farcs6$, using 250 radial collocation points and the following values for its hyperparameters: $\alpha=1.05$ and $w_{smooth}= 10^{-4}$. In \texttt{frank}, $\alpha$ controls the suppression of poorly constrained, low-S/N spatial frequencies, while $w_{smooth}$ controls the smoothness of the inferred power spectrum \citep{frank}.}

\begin{figure*}[t]
\centering
\includegraphics[width=0.95\textwidth]{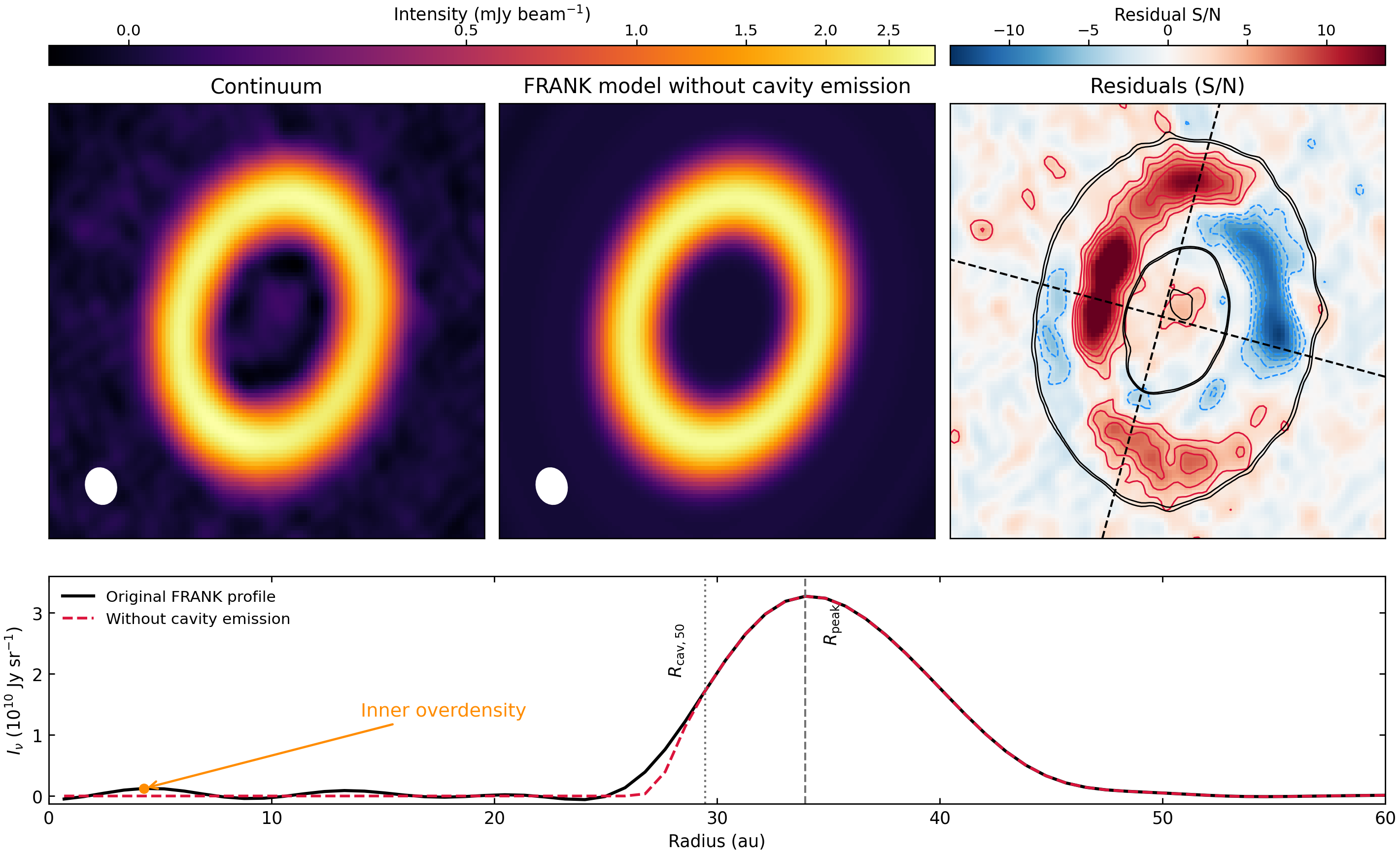}
\caption{
Continuum emission, axisymmetric model, residuals, and radial brightness
profile of UX~Tau~A.
\textit{Top left:} ALMA Band~6 continuum image obtained with
\texttt{robust}=0.5, showing the bright outer dust ring and compact emission
inside the cavity. The synthesized beam is shown in the lower-left corner.
\textit{Top middle:} Axisymmetric continuum model constructed from the
\texttt{frank} radial brightness profile after suppressing the reconstructed
emission inside the cavity (Section~\ref{sec:frank}). The model was sampled at
the observed $uv$ coordinates and imaged using the same \texttt{tclean}
parameters as the data.
\textit{Top right:} Residual map,
$(I_{\nu,\mathrm{data}}-I_{\nu,\mathrm{model}})/\sigma$, in units of the image
rms. Red solid and blue dashed contours show positive and negative residuals,
respectively, at $3$, 5, 7, and 9$\sigma$. The localized positive residual
inside the cavity corresponds to the compact continuum emission discussed in
Section~\ref{sec:compact}.
\textit{Bottom:} Azimuthally averaged radial brightness profile reconstructed
with \texttt{frank}. The solid black
line shows the original profile, while the dashed red line
shows the modified profile obtained by suppressing the
emission inside the cavity to construct the axisymmetric
baseline model. Their difference at small radii indicates
the excluded cavity emission (``Inner overdensity'').
The vertical lines mark the outer-ring peak, $R_{\rm peak}$,
and the cavity radius, $R_{\rm cav,50}$, defined at 50\%
of the peak brightness on the inner flank of the ring.}
\label{fig:cont_model_resid}
\end{figure*}

From the reconstructed radial brightness profile, the outer dust ring peaks at
$R_{\rm peak}=0\farcs254$ ($\approx35.8$~au), consistent with previous
estimates of the ring location \citep{Pinilla2018b}. We define the cavity
radius as the location where the intensity rises to 50\% of this peak on the
inner flank, yielding $R_{\rm cav,50}=0\farcs208$ ($\approx29.3$~au).
These characteristic radii are shown together with the reconstructed radial
brightness profile in Figure~\ref{fig:cont_model_resid}.

Following the spirit of the complementary imaging approaches
used to investigate compact cavity emission in PDS~70
\citep{benisty2021}, we construct an axisymmetric baseline
for the image-plane residual analysis by suppressing the
reconstructed emission interior to the cavity in the
\texttt{frank} radial profile. The resulting axisymmetric
model is sampled at the observed $uv$ coordinates and
imaged using the same \texttt{tclean} parameters as the data.
This procedure preserves the radial structure of the
outer dust ring while allowing emission within the cavity
to remain in the residual image rather than being partially
incorporated into the azimuthally averaged model.

Figure~\ref{fig:cont_model_resid} compares the observed continuum image, this
axisymmetric model, and the corresponding residual map in signal-to-noise
units. A spatially localized positive residual is recovered inside the cavity
at the position of the compact continuum feature identified in
Section~\ref{sec:compact}. Because this emission is confined to a limited
azimuthal sector, it is not described by the outer axisymmetric disk model.
Significant residuals are also present along the outer ring. These may arise
from a combination of genuine azimuthal structure in the disk and limitations
of the adopted axisymmetric reconstruction, including imperfect
characterization of the disk geometry. The coherent azimuthal residual
structure may be related to features previously identified in scattered-light
observations of UX~Tau~A \citep{Menard2020,Garufi2024}. However, these
features are not uniquely attributable to spiral arms and may instead reflect
azimuthal brightness variations, mild ring eccentricity, or other departures
from circular symmetry that should be explored in future work.

\subsection{Kinematic fit}\label{sec:eddy}


To locate the disk dynamical center and orientation, we model the
$^{12}$CO ($J{=}2$--1) velocity field with a Keplerian model using
\texttt{EDDY} \citep{eddy}.
The fit is performed directly on the velocity map obtained
with \texttt{bettermoments} \citep{bm}, using the
\texttt{EDDY} \texttt{fit\_map} routine. The corresponding
uncertainty map, computed by propagating the spectral-channel
noise through the first-moment calculation in
\texttt{bettermoments}, is supplied as input to the fit.

The free parameters are the offsets of the dynamical center
($\Delta x_0,\Delta y_0$), the disk position angle (PA), the systemic
velocity $v_{\rm LSR}$, the stellar mass $M_\star$, {and the normalization $z_0$ and power-law index $\psi$ of the adopted emitting-surface profile,
parameterized as}
\begin{equation}
z(r) = z_0
\left(\frac{r}{1^{\prime\prime}}\right)^{\psi}.
\end{equation}

{We also explored a tapered power-law prescription for the
CO emitting surface, implemented in \texttt{EDDY} as}
\begin{equation}
z(r) = z_0
\left(\frac{r}{1^{\prime\prime}}\right)^{\psi}
\exp\left[-\left(\frac{r}{r_{\rm taper}}\right)^{q_{\rm taper}}\right],
\end{equation}
{however, the tapered fits favored parameter combinations for
which the exponential term approaches unity over the fitted
radial range, effectively reducing the emitting-surface
prescription to a simple power law. We therefore adopt the
non-tapered power-law profile for our fiducial kinematic fit.}



We fix the distance to 141~pc and adopt an inclination of $i = 41\fdg96$, from the visibility-domain geometry fit described in Section~\ref{sec:frank}. The fit is performed over radii from $r_{\rm min}=2\times b_{\rm maj}=0\farcs173$ (where $b_{\rm maj}$ is the synthesized beam major axis) to $r_{\rm max}=1\farcs1$. {The inner cutoff excludes the beam-smeared central region, where unresolved velocity gradients can bias the inferred kinematics, while the outer cutoff restricts the fit to the region with coherent, sufficiently strong CO emission and avoids the low-S/N outer edge of the velocity field.
The compact continuum source lies well inside the region excluded from the kinematic fit, and the velocity field at its location is not directly constrained by \texttt{EDDY}.} We use a Markov Chain Monte Carlo (MCMC) approach with the affine-invariant ensemble sampler \texttt{emcee} \citep{emcee}. {
We adopt uniform priors of
$-0\farcs05 < \Delta x_0 < 0\farcs05$,
$-0\farcs05 < \Delta y_0 < 0\farcs05$,
$5.2 < v_{\rm LSR} < 5.6$~km\,s$^{-1}$,
$1.1 < M_\star/M_\odot < 1.5$,
$0\farcs001 < z_0 < 0\farcs20$,
and $0.1 < \psi < 6.0$.
For the disk position angle, we instead adopt a Gaussian
prior centered at $346\fdg95$ with a standard deviation
of $5^\circ$.}

{The fit is run with 64 walkers for 1000 steps following a 500-step burn-in.} The best-fit parameters and uncertainties, corresponding to the 16th and 84th percentiles
of the posterior distributions, are listed in
Table~\ref{tab:fitparams}. The resulting posterior distributions are shown in Appendix~\ref{app:eddy_corner}.
The corresponding velocity residuals
($v_{\rm obs}-v_{\rm model}$) are presented in
Appendix~\ref{app:eddy_residuals}.

\begin{table}[ht!]
\centering
\begin{tabular}{lc}
\hline\hline
Parameter & Value \\ \hline
$\Delta x_0$ (\arcsec) & $0.0110 \pm 0.0001$ \\
$\Delta y_0$ (\arcsec) & $0.0081 \pm 0.0001$ \\
PA ($^\circ$) & $345.700^{+0.016}_{-0.015}$ \\
$v_{\mathrm{LSR}}$ (km\,s$^{-1}$) & $5.3272 \pm 0.0004$ \\
$M_\star$ ($M_\odot$) & $1.2545 \pm 0.0006$ \\
$z_0$ (\arcsec) & $0.1063 \pm 0.0005$ \\
$\psi$ & $4.2743 \pm 0.0028$ \\
\hline
\end{tabular}
\caption{
Best-fit parameters from Keplerian velocity-field modeling of the
$^{12}$CO ($J{=}2$--1) first-moment map using \texttt{EDDY}.
Quoted uncertainties correspond to the 16th and 84th percentiles
of the posterior distributions.
The positional offsets $(\Delta x_0,\Delta y_0)$ are measured
relative to the phase center.
The emitting-surface parameters $z_0$ and $\psi$ are treated
as nuisance parameters rather than precise constraints on
the vertical disk structure.
}
\label{tab:fitparams}
\end{table}




{The best-fit kinematic model reproduces the large-scale CO velocity field
and yields a well-defined dynamical center, marked by the intersecting axes
in the right panel of Figure~\ref{fig:cont_m1}.} Relative to this center, the centroid of the localized millimeter excess inside the cavity lies at a projected separation of $\rho = 0\farcs041 \pm 0\farcs005$ ($5.8 \pm 0.7$~au), at a position angle of PA $\approx 301^\circ$ measured east of north.

Because CO emission traces warm molecular layers above the disk
midplane \citep[e.g.,][]{pinte2018,teague2018}, our kinematic
model includes an elevated emitting surface. 
To assess the sensitivity of the inferred dynamical center to the adopted surface geometry, {we explored the two different parameterizations presented here, finding that the inferred dynamical-center offsets $(\Delta x_0,\Delta y_0)$ remained similar within 1 mas. This indicates that the inferred displacement of the compact millimeter emission is not sensitive to the adopted CO emitting-surface parameterization.}

{Finally, the velocity residual map (Figure~\ref{fig:eddy_residuals}) shows red- and blue-shifted structure in the central region. We cannot robustly determine whether these residuals represent localized kinematic perturbations associated with the compact continuum source. As noted above, the source lies inside the inner radius excluded from the \texttt{EDDY} fit, where beam smearing and unresolved velocity gradients become increasingly important. 
At the coarse spectral resolution of these data, $\Delta v=0.64$~km\,s$^{-1}$, planet-induced velocity perturbations remain unresolved or confined to a single independent velocity element, whereas observations at $\sim0.1$--$0.2$~km\,s$^{-1}$ spectral can recover such features across multiple channels \citep{Pinte2020}. The compact source also lies close to the disk major axis, where planet-induced velocity perturbations are intrinsically more difficult to detect \citep{Pinte2020}. Higher spatial and spectral resolution CO observations are therefore required to determine whether the central velocity residuals are physically associated with the compact continuum source.}

\subsection{Dust mass estimate}
\label{sec:dustmass}

Assuming that the compact continuum emission arises from isothermal, optically thin dust emission, its dust mass can be estimated as \citep{Hildebrand1983,Beckwith1990,Andrews2020}

\begin{equation}
M_{\rm dust} = \frac{F_\nu d^2}{\kappa_\nu B_\nu(T_{\rm dust})},
\end{equation}

where $F_\nu$ is the flux density, $d$ is the distance, $\kappa_\nu$ is the dust opacity, and $B_\nu(T_{\rm dust})$ is the Planck function at the dust temperature $T_{\rm dust}$.

We adopt a distance of 141~pc and a dust opacity at 1.3~mm of
$\kappa_{1.3,\rm mm}=3.63\ {\rm cm^2,g^{-1}}$, corresponding to the fiducial DSHARP dust-opacity model \citep{Birnstiel2018}. We further adopt a characteristic dust temperature of $T_{\rm dust}=26$~K, following the value assumed for CPD candidates in PDS~70 \citep{benisty2021}. This temperature should be regarded as a conservative benchmark for comparison with previous CPD studies, as material located at only $\sim6$--7~au from UX~Tau~A may be substantially warmer.
For a beam-constrained Gaussian integrated flux density of $F_\nu = 132 \pm 31~\mu$Jy, where the uncertainty includes the statistical fit uncertainty and a 5\% absolute flux calibration uncertainty added in quadrature, we infer a dust mass of $0.030 \pm 0.007\,M_\oplus$, {where the quoted uncertainty propagates the uncertainty in the measured continuum flux density.}

The inferred dust mass is broadly consistent with theoretical expectations of CPDs. Models of dust evolution in CPDs predict dust masses spanning $\sim10^{-3}$--$10^{-1}\,M_\oplus$, depending on the planet mass, disk age, and grain growth efficiency \citep[e.g.,][]{zhu2015}. The estimated mass is also comparable to values inferred for the compact millimeter source associated with PDS~70c \citep{Isella2019,benisty2021}, while remaining below current upper limits for most non-detections in transition disks \citep[e.g.,][]{Andrews_ea_2018}. However, it is substantially smaller than the dust masses inferred for disks around isolated planetary-mass companions such as OTS~44 and 2M1207b \citep[e.g.,][]{Joergens2013,Bayo2017,Ricci2017}, which are thought to represent a different evolutionary environment and may not be directly comparable to circumplanetary disks embedded within protoplanetary disks.

\section{Discussion} \label{sec:disc}

The millimeter continuum morphology of UX~Tau~A, with a compact source offset from the CO-defined dynamical center by $5.8 \pm 0.7$~au and confined to a limited azimuthal sector within the cavity, argues for a localized feature rather than an imaging artifact or smooth axisymmetric component. Together with its modest inferred dust mass (Section~\ref{sec:dustmass}), these properties motivate scenarios involving local concentrations of material inside the cavity, including structures associated with an embedded low-mass companion.

Located at a deprojected separation of $\sim7$~au from the central star (assumed to lie at the CO-defined dynamical center), the compact source resides where hydrodynamical simulations predict efficient dust trapping or the formation of circumplanetary material in the presence of an embedded planet or companion {\citep[e.g.,][]{pinilla2012,Birnstiel2013,zhu2015,drazkowska2018}.} The inferred dust mass is comparable to estimates for circumplanetary material in PDS~70 and falls within the range predicted for CPDs in similar environments, while allowing for higher true dust temperatures at this small radius and therefore lower actual masses.

The $^{12}$CO kinematics provide additional context for interpreting the compact continuum source. The observed velocity field is well described by smooth Keplerian rotation on large scales, and the \texttt{EDDY} model reproduces the overall moment-1 velocity pattern. {Nevertheless, the velocity residual map shows red- and blue-shifted structure in the central region, including near the compact continuum emission. We cannot robustly determine whether these residuals represent localized kinematic perturbations associated with the compact source.} The angular resolution ($0\farcs086\times0\farcs073$) and channel spacing (0.635~km\,s$^{-1}$) limit the sensitivity to small-scale planet-induced signatures. Moreover, the compact source lies close to the projected disk major axis, where departures from Keplerian rotation are intrinsically harder to distinguish from the background velocity gradient. {Therefore, the current gas observations neither provide robust kinematic evidence for nor rule out the presence of an embedded companion.}

{The difference between the continuum center inferred from axisymmetric visibility modeling and the dynamical center derived from the CO kinematics may also point to departures from axisymmetry in the cavity. Eccentric dust cavities have been identified in other transition disks, notably MWC~758, where the cavity edge is well described by an ellipse with one focus at the stellar position \citep{Dong2018mwc}. However, the continuum and kinematic centers in UX~Tau~A are obtained through different modeling approaches and may be affected by asymmetric emission and assumptions about the CO emitting surface. We therefore cannot establish whether the cavity is intrinsically eccentric from the present analysis.}

The observed peak intensity ($\sim0.1~{\rm mJy~beam^{-1}}$ at 230.5~GHz) corresponds to a beam-averaged brightness temperature of $T_{\rm b}\approx4.1$~K. {Because the intrinsic size of the compact source is not constrained by the present observations, this beam-averaged value does not provide a direct measurement of its intrinsic brightness temperature.} If the emission originates from an optically thick CPD with a characteristic radius of $\sim0.1$--0.3~au, the emitting region would be substantially smaller than the synthesized beam, implying intrinsic brightness temperatures $T_{\rm b}\gtrsim50$--200~K, consistent with inner-disk dust temperatures. For the measured Band~6 flux density of $\sim0.1$~mJy, such temperatures naturally correspond to emitting areas on CPD scales, whereas reproducing the same flux with a multi-au structure would require lower surface brightness more typical of an extended disk feature.

For a Jovian-mass companion at a separation of $\sim$6--7~au around a $\sim$1.25~$M_\odot$ star, the Hill radius is $R_{\rm H}\sim0.4$--0.7~au for planet masses of 1--5~$M_{\rm Jup}$. Hydrodynamical calculations indicate that circumplanetary disks are tidally truncated at $\sim$0.3--0.4~$R_{\rm H}$ \citep{Martin2011}, implying characteristic CPD radii of only $\sim$0.1--0.3~au in this regime. In contrast, vortex-like dust concentrations are expected to extend over several local pressure scale heights; for a typical disk aspect ratio of $H/r\sim0.05$--0.1 at 6--7~au, the pressure scale height is $H\sim0.3$--0.7~au, implying vortex sizes of order $\sim$1--3~au. The present observations do not spatially resolve the compact source and therefore provide no direct constraint on its intrinsic size, but future measurements of the spatial extent of the emission could distinguish between these scenarios: sub-au scales would favor material concentrated within a planetary Hill sphere (a CPD or dust trapped near a forming planet), whereas emission extending over several au would more naturally indicate larger-scale cavity structures such as vortices.

UX~Tau~A already shows independent signatures of dynamical complexity in its inner regions. Infrared interferometry reveals a pronounced misalignment between the inner and outer disk components \citep{bohn2022}, and infrared variability has been interpreted as evidence for a precessing or warped inner disk \citep{espaillat2024}. The compact millimeter emission detected here may therefore trace material associated with the dynamical processes operating inside the cavity, potentially including interactions between an embedded low-mass companion and the surrounding disk.

Previous searches for stellar multiplicity using spectroscopy, speckle interferometry, astrometry, and near-infrared interferometry collectively rule out stellar companions from sub-au to tens-of-au separations. Speckle interferometry excludes stellar companions more massive than $\sim0.1\,M_{\odot}$ at separations of $3.5$–$225$~au \citep{Pott2010}, and VLTI/GRAVITY K-band visibilities and closure phases are well reproduced by star+disk models with no evidence for a luminous secondary source \citep{bohn2022}, further disfavoring stellar or massive brown-dwarf companions. Gaia DR2--DR3 proper-motion anomalies exclude companions more massive than $\sim$30–40~$M_{\rm J}$ at separations of $\sim$0.3–10~au \citep{vioque2025}, and dynamical constraints combining Gaia and Hipparcos astrometry show that the significant astrometric signature in UX~Tau~A is best explained by a close-in perturber rather than the more distant UX~Tau~B or C companions \citep{Blakely2026}. At the separation of our compact continuum source ($\sim7$~au), the \cite{Blakely2026} modeling prefers companion masses below $\sim$30~$M_{\rm J}$.



An alternative explanation is a chance alignment with a background source. UX~Tau has a proper motion of order $\sim$20--30~mas~yr$^{-1}$, so over a $\sim$5~yr baseline a background object would shift by $\sim$100--150~mas. In contrast, emission bound to UX~Tau~A (either circumplanetary material or a dust concentration in the disk) will share the stellar proper motion and exhibit only modest Keplerian motion at $\sim$6--7~au, of order $\sim$10--30~mas over the same interval. Although UX~Tau~A has been observed previously with ALMA, the highest-resolution archival continuum data have a synthesized beam of $\sim0\farcs12$ \citep{Long2018}, comparable to the expected displacement of a background source over the available temporal baseline and therefore insufficient for a robust astrometric test. High-precision astrometry with future long-baseline ALMA observations will thus provide a straightforward way to distinguish between a background source and emission associated with UX~Tau~A, and would also supply a positional prior for interferometric searches for an embedded companion (e.g., with VLTI/GRAVITY; \citealt{Wang2021}).

Altogether, UX~Tau~A emerges as a promising system for probing small-scale dust structures and potential planet–disk interaction inside a well-characterized transition disk cavity. The combination of a large millimeter cavity, inner–outer disk misalignment, variability consistent with a warped or precessing inner disk, and a compact, non-axisymmetric millimeter source at a few au closely echoes theoretical expectations for disks hosting embedded companions shaping their inner regions. High-resolution, multi-wavelength ALMA imaging combined with near-infrared interferometry will be particularly powerful for distinguishing whether the compact millimeter emission is associated with material orbiting an embedded low-mass companion, either planetary or sub-stellar.


\section{Conclusions}\label{sec:conclusions}
\begin{enumerate}

\item We detect a compact millimeter continuum source inside the cavity of UX~Tau~A at a {projected separation of $0\farcs041 \pm 0\farcs005$ ($5.8 \pm 0.7$~au)
from the CO-defined dynamical center, at a position angle
of $\mathrm{PA}\approx301^\circ$. This corresponds to a
deprojected orbital radius of $\sim7$~au if the source is
coplanar with the disk.} {The source has S/N~$\approx6.2$ in our $0\farcs07$-resolution ALMA Band~6 image.} The outer dust ring peaks at $R_{\rm peak}\approx36$~au, and the cavity radius defined at 50\% of the peak intensity is $R_{\rm cav,50}\approx30$~au.

\item Keplerian modeling of the $^{12}$CO ($J{=}2$--1) velocity field with \texttt{EDDY} yields a well-defined dynamical center and reproduces the large-scale rotation pattern. The compact continuum source is significantly offset from this kinematic center, distinguishing it from stellar or inner disk emission.

\item Imaging tests demonstrate that the inner emission persists across different weighting schemes and remains confined to the same azimuthal sector within the cavity. Relative to the axisymmetric outer-disk baseline constructed from the \texttt{frank} reconstruction, the compact emission appears as a spatially localized positive residual.

\item {Assuming optically thin emission, the compact source flux implies a dust mass of $\sim0.03\,M_\oplus$, comparable to estimates for circumplanetary material in PDS~70.} The observed peak intensity ($109\pm17~\mu$Jy\,beam$^{-1}$ at 230.5~GHz) corresponds to a beam-averaged brightness temperature of $T_{\rm b}\approx4.1$~K. If the emission arises from a compact ($\sim0.1$--0.3~au) optically thick structure, its intrinsic brightness temperature would be $\gtrsim50$--200~K, comparable to expected CPD dust temperatures. 

\item For a Jovian-mass companion at $\sim$7 au around a $\sim$1.25~$M_\odot$ star, the Hill radius is $R_{\rm H}\sim0.4$--0.7 au and circumplanetary disks are expected to be tidally truncated at $\sim$0.3--0.4\,$R_{\rm H}$, implying characteristic CPD radii of $\sim$0.1--0.3 au. These scales are well below the spatial resolution of the present observations. Future observations capable of measuring the spatial extent of the compact emission could provide an important diagnostic of its nature. Emission confined to sub-au scales would favor material concentrated within a planetary Hill sphere, such as a circumplanetary disk or dust trapped in the immediate vicinity of a forming planet, whereas emission extending over several au would be more consistent with larger-scale cavity structures such as vortices or other localized dust concentrations.
\end{enumerate}

UX~Tau~A thus represents a particularly useful setting to probe small-scale dust structures and potential planet–disk interaction inside a well-characterized transition-disk cavity. Higher-sensitivity, multi-wavelength ALMA observations and near-infrared interferometry will be essential to distinguish between a circumplanetary disk and a dynamically induced dust concentration and to test whether the compact millimeter emission traces a forming planetary system. If confirmed as circumplanetary material, the UX~Tau~A inner source would represent only the second known CPD detected in the millimeter continuum, after PDS~70c.

\begin{acknowledgments}

We thank Paola Pinilla for her contributions to this work
and for helpful discussions and comments on the manuscript.

This paper makes use of the following ALMA data:
ADS/JAO.ALMA\#2021.1.00994.S.
ALMA is a partnership of ESO (representing its member states),
NSF (USA) and NINS (Japan), together with NRC (Canada),
MOST and ASIAA (Taiwan), and KASI (Republic of Korea),
in cooperation with the Republic of Chile.
The Joint ALMA Observatory is operated by ESO, AUI/NRAO and NAOJ.

M.R.\ acknowledges support from the National Agency for
Research and Development (ANID), Scholarship Program,
Doctorado Becas Nacionales/2023 - 21230896.

L.P.\ acknowledges support from ANID BASAL project FB210003
and ANID FONDECYT Regular \#1262272.

S.F.\ acknowledges funding from the European Union
(ERC, UNVEIL, 101076613).

V.V.G.\ acknowledges support from FONDECYT Regular 1221352,
from the National Agency for Research and Development (ANID)
CATA-Basal FB210003, and from ANID--Millennium Science
Initiative Program--Center Code NCN2024\_001.

\end{acknowledgments}

\vspace{5mm}
\facilities{ALMA}

\software{CASA \citep{CASA2022}, \texttt{bettermoments} \citep{bm}, \texttt{EDDY} \citep{eddy}, \texttt{frank \citep{frank}}, \texttt{emcee} \citep{emcee}, \texttt{Matplotlib} \citep{matplotilb}, \texttt{numpy} \citep{numpy}}

\appendix

\section{Additional Imaging Tests}\label{app:imaging_tests}
\setcounter{figure}{0}
\renewcommand{\thefigure}{A\arabic{figure}}

\subsection{Self-calibration sequence}\label{app:selfcal}

\begin{figure}[ht!]
\centering
\includegraphics[width=1.0\linewidth]{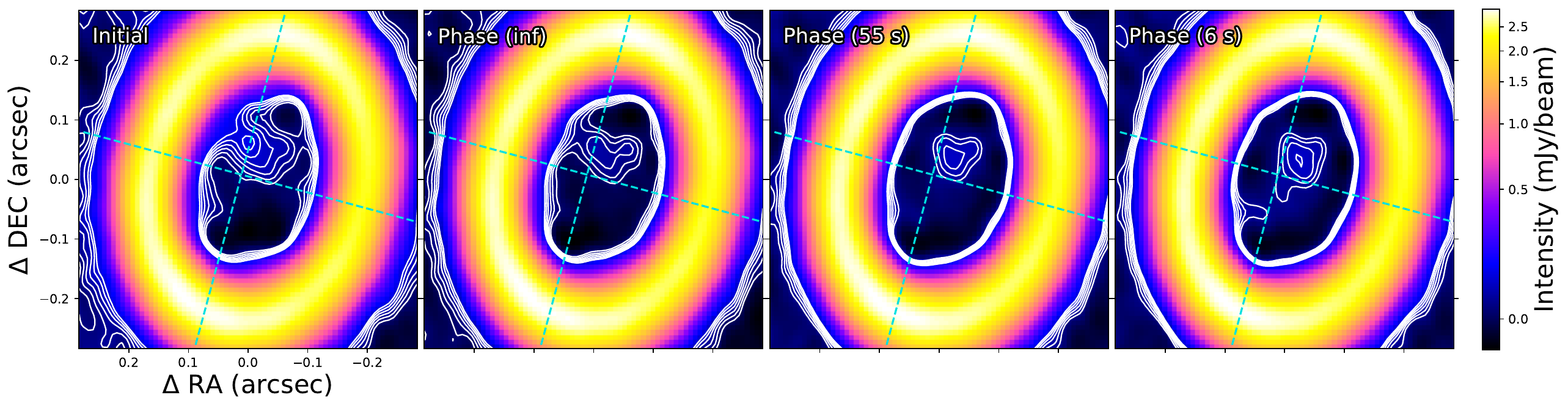}
\caption{Sequence of continuum images showing successive phase-only self-calibration stages. The panels are ordered chronologically from left to right and show the initial pipeline-calibrated image followed by successive phase-only self-calibration iterations with solution intervals of \texttt{inf}, 55~s, and 6~s. The rightmost panel corresponds to the final self-calibrated image. All panels are restored with the same synthesized beam ($0\farcs072\times0\farcs060$, PA $=15\fdg4$) and displayed on the same intensity scale. Contours are plotted from $3\sigma$ to $8\sigma$ in steps of $1\sigma$. The compact inner source persists throughout the self-calibration sequence, validating its detection.}
\label{fig:A2}
\end{figure}

To verify that the compact continuum emission inside the cavity is not introduced or enhanced by self-calibration, we inspected its behavior throughout the self-calibration sequence. Figure~\ref{fig:A2} shows a progression of continuum images, from the initial pipeline-calibrated data {(labeled ``Initial'' in Figure~\ref{fig:A2})} through successive rounds of phase-only self-calibration done when the data from SB, MB, and LB configurations were combined {(labeled ``Phase'' and the time interval in Figure~\ref{fig:A2})}. At each stage, the compact inner feature is recovered at a similar location and with comparable morphology, while the overall image fidelity and dynamic range improve. The persistence of the feature throughout the self-calibration process demonstrates that it is not an artifact of a specific self-calibration solution or interval, but is already present in the pipeline-calibrated visibilities.

\subsection{Exploring \texttt{robust} parameters on a grid}\label{app:robustness}
Because the compact emission lies close to a bright ring and has a modest S/N, we tested its sensitivity to the imaging weights by re-imaging the combined continuum visibilities with a set of Briggs \texttt{robust} parameters. We adopt four representative values, $\texttt{robust}=\{0.0,\,0.3,\,0.5,\,1.0\}$, which span the resolution--sensitivity trade-off from higher angular resolution (lower \texttt{robust}) to higher surface-brightness sensitivity (higher \texttt{robust}). All images were generated with the same \texttt{tclean} setup (cell size, image size, multiscale deconvolution scales, and CLEAN mask geometry), and were restored with the corresponding synthesized beam for each weighting.

\begin{table}[ht!]
\centering
\begin{tabular}{ccccc}
\hline\hline
\texttt{robust} &
Beam size &
Beam PA  &
Peak intensity $\pm$ RMS &
Peak S/N \\
 &
 (mas $\times$ mas) &
 ($^\circ$) &
 ($\mu$Jy\,beam$^{-1}$) &
inside cavity \\
\hline
0.0 & $52.7\times40.9$ & 10.6 & $89.4 \pm 21.7$ & 4.12 \\
0.3 & $64.8\times50.8$ & 23.7 & $98.5 \pm 18.6$ & 5.28 \\
0.5 & $72.1\times59.9$ & 15.4 & $108.9 \pm 17.4$ & 6.25 \\
1.0 & $88.0\times73.7$ & 15.1 & $190.4 \pm 16.5$ & 11.57 \\
\hline
\end{tabular}
\caption{
Imaging parameters for the continuum maps produced with four Briggs \texttt{robust} values. Listed are the synthesized beam size (major $\times$ minor axis) and its position angle, the peak intensity of the compact emission inside the cavity, and its corresponding peak signal-to-noise ratio. The compact emission is recovered across the full range of imaging weightings. The dependence of the measured peak intensity on the synthesized beam size is shown in Figure~\ref{fig:peak_vs_beam}.
}
\label{tab:robust}
\end{table}

\begin{figure}[t]
\centering
\includegraphics[width=0.98\textwidth]{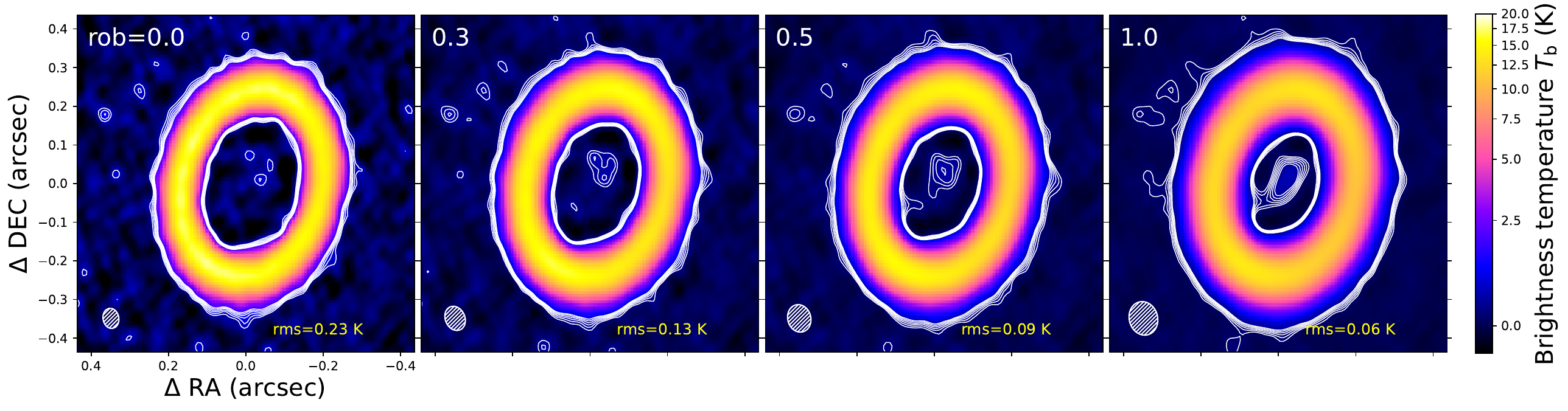}
\caption{
Continuum images of UX~Tau~A generated using different Briggs \texttt{robust} parameters. White contours show emission levels from 3 to 8$\sigma$ in steps of 1$\sigma$. {The white ellipse in the lower-left corner of each panel shows the
corresponding synthesized beam.} The compact emission feature inside the cavity is recovered at a consistent azimuthal location in all imaging trials for which the cavity is spatially resolved, demonstrating that its detection is not strongly sensitive to the adopted imaging weights. Its apparent morphology evolves with angular resolution: at higher \texttt{robust} values (larger synthesized beam and increased surface-brightness sensitivity), the emission becomes more extended and blends with surrounding low-level cavity emission. Consistent with this behavior, the peak S/N increases with beam size more rapidly than expected from the modest decrease in image rms alone, suggesting that the emission includes structure on scales comparable to the synthesized beam. In the lowest-resolution images, tentative bridge-like emission connecting the compact source to the inner edge of the outer ring is also visible. These trends indicate that the cavity emission may comprise both a localized compact component and surrounding extended emission, although higher angular resolution observations are required to determine their relative contributions.}
\label{fig:robustseq}
\end{figure}

Figure~\ref{fig:robustseq} shows the resulting continuum maps for the different imaging weights. In all cases where the cavity is spatially resolved, the inner emission is recovered at a consistent azimuthal location within the cavity. Its apparent morphology evolves with the synthesized beam: at higher \texttt{robust} (larger beams), the emission becomes more extended and may show a tentative low-level connection to the inner edge of the ring. The measured peak S/N increases toward higher \texttt{robust} values (Table~\ref{tab:robust}), from $\sim4.1$ at \texttt{robust}=0.0 to $\sim11.6$ at \texttt{robust}=1.0.

\begin{figure}
\centering
\includegraphics[width=0.65\textwidth]{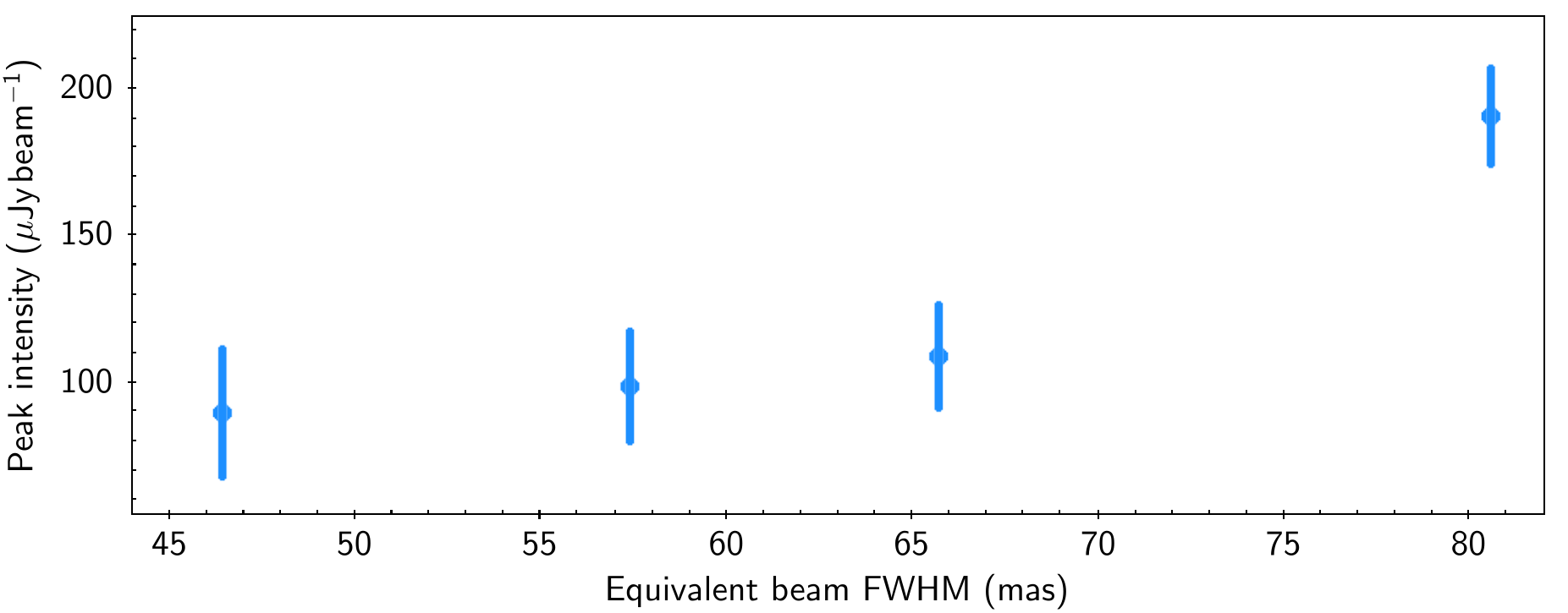}
\caption{{Peak intensity of the compact emission as a function of the equivalent synthesized beam size, defined as $\sqrt{b_{\rm maj}b_{\rm min}}$. Error bars correspond to the image rms measured in each map. For equivalent beam sizes between $\sim46$ and 66~mas, the measured peak intensity increases only modestly and remains consistent within the image rms uncertainties. At the largest beam size, $\sim81$~mas, the peak intensity increases substantially, consistent with increased blending of the compact emission with surrounding low-surface-brightness cavity emission. Together with the \texttt{robust} parameter sequence shown in Fig.~\ref{fig:robustseq}, this behavior suggests that the cavity emission includes a localized compact component together with surrounding lower-surface-brightness emission.}}
\label{fig:peak_vs_beam}
\end{figure}

To quantify the dependence of the cavity emission on angular resolution,
Figure~\ref{fig:peak_vs_beam} shows the measured peak intensity as a function
of the equivalent synthesized beam size, {defined as
$\sqrt{b_{\rm maj}b_{\rm min}}$. For equivalent beam sizes between $\sim46$
and 66~mas, the measured peak intensity increases only modestly, from
$\sim89$ to $\sim109~\mu$Jy\,beam$^{-1}$, and remains consistent within the
image rms uncertainties. At the largest beam size, $\sim81$~mas, the peak
intensity increases to $\sim190~\mu$Jy\,beam$^{-1}$, consistent with increased
blending of the compact emission with surrounding low-surface-brightness
cavity emission.} This behavior indicates that the cavity emission includes
structure on spatial scales comparable to the synthesized beam and is
consistent with the increasing prominence of extended low-surface-brightness
emission in the lower-resolution images. These tests demonstrate that the
localized excess persists across a broad range of imaging weights and remains
confined to the same general azimuthal sector within the cavity. This
persistence argues against a side-lobe pattern or an unstable CLEAN artifact
tied to a specific beam shape.

\section{Channel maps of the $^{12}$CO(2--1) emission}\label{app:channels}
\setcounter{figure}{0}
\renewcommand{\thefigure}{B\arabic{figure}}

\begin{figure*}
\centering
\includegraphics[width=\textwidth]{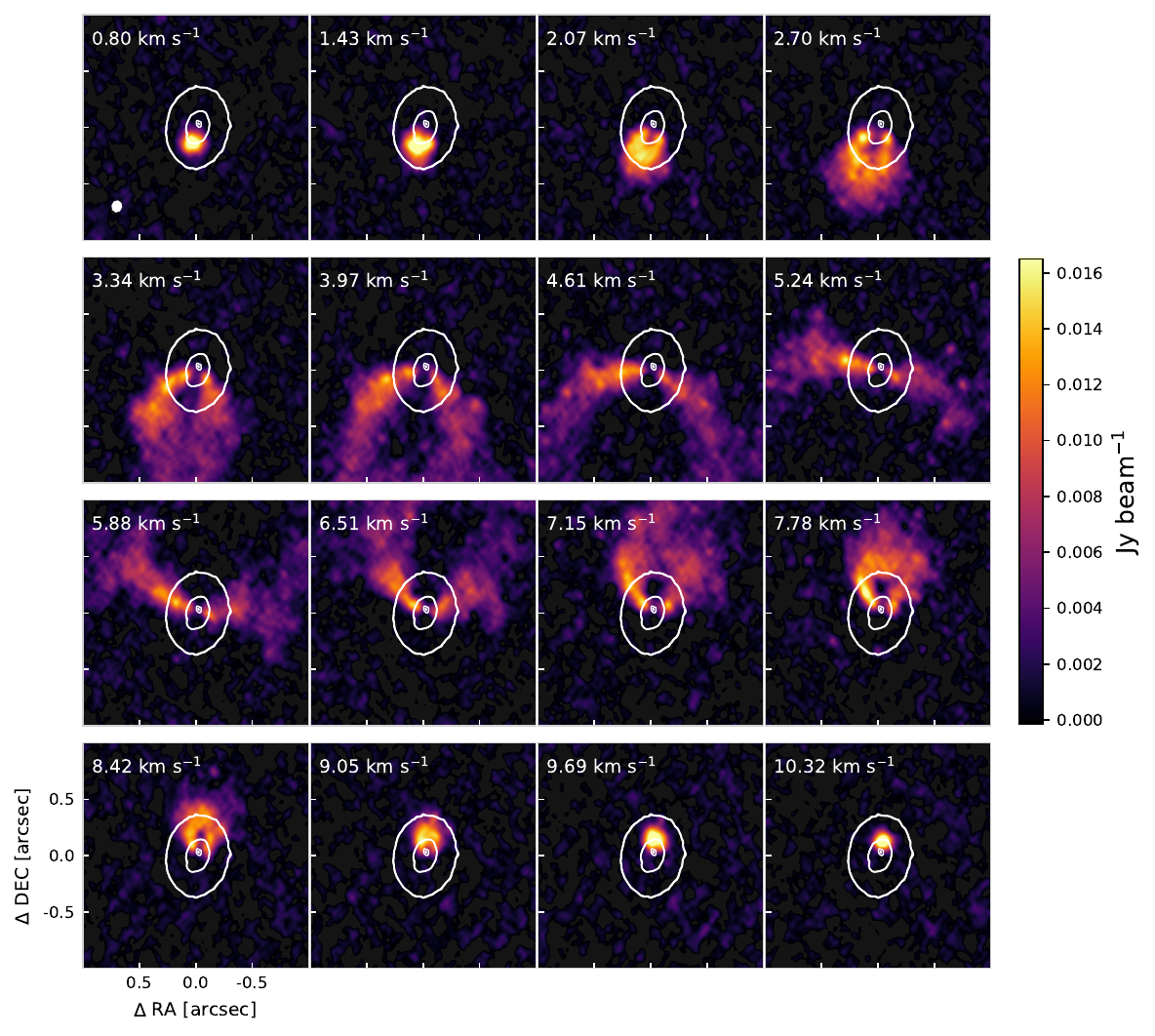}
\caption{
Channel maps of $^{12}$CO ($J{=}2$--1) toward UX~Tau~A. Each panel shows a $2''\times2''$ ($\sim 282\times 282$ au) field of view centered on the CO dynamical center (Section~\ref{sec:eddy}), labeled by the LSR velocity of the channel in km\,s$^{-1}$. The synthesized beam ($0\farcs0865\times0\farcs0732$, PA $=9\fdg89$) is shown in the upper-left panel. Channels are spaced by $\Delta v = 0.64$~km\,s$^{-1}$ and are displayed using a common linear intensity scale. White contours show the 1.3 mm continuum emission at 5, 6, and 7$\sigma$, tracing the dust ring and the compact continuum source within the cavity.
The CO emission exhibits the characteristic butterfly pattern of Keplerian rotation and does not show any obvious localized CO emission counterpart at the position of the compact continuum source.
}
\label{fig:channels}
\end{figure*}

For completeness, in Figure~\ref{fig:channels} we show representative $^{12}$CO channel maps. {They show that the CO emission follows the expected large-scale Keplerian rotation pattern. Given the relatively coarse velocity resolution of $\Delta v = 0.64$~km\,s$^{-1}$, these channel maps do not provide a sensitive test for localized kinematic perturbations at the position of the compact continuum source.}

\section{CO Kinematics and Dynamical-Center Validation}
\label{app:co_kinematics}
\setcounter{figure}{0}
\renewcommand{\thefigure}{C\arabic{figure}}

In this appendix we present additional details of the CO kinematic modeling used to determine the disk dynamical center. 

\subsection{Posterior distributions of the kinematic fit}
\label{app:eddy_corner}

\begin{figure}
    \centering
    \includegraphics[width=\columnwidth]{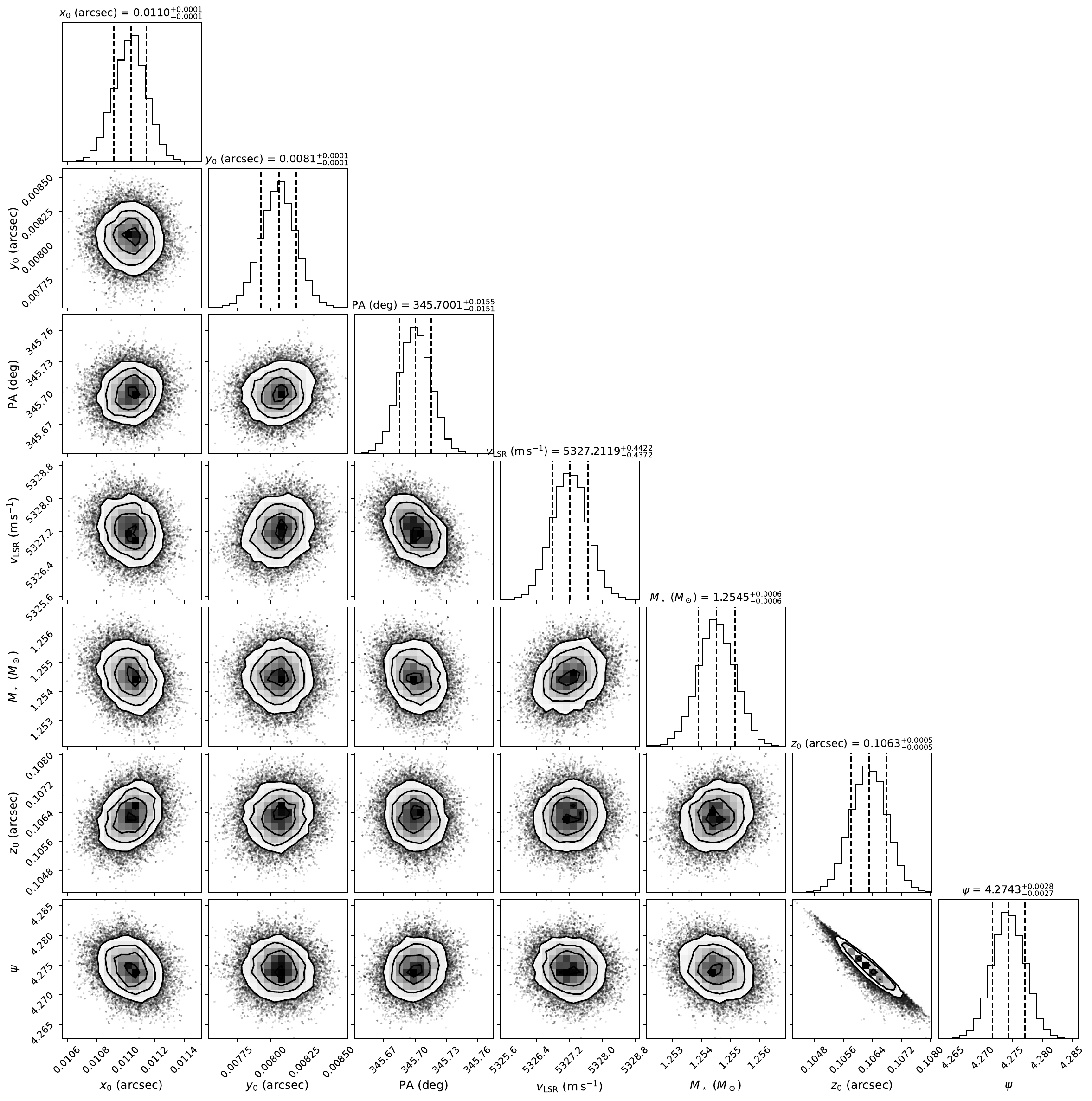}
    \caption{Corner plot showing the posterior distributions of the seven
free parameters in the \texttt{EDDY} kinematic fit to the
$^{12}$CO ($J{=}2$--1) velocity field.
Contours indicate the 68\% and 95\% credible regions.
}
    \label{fig:eddy_corner}
\end{figure}

Figure~\ref{fig:eddy_corner} shows the marginalized posterior
distributions and joint parameter correlations for the seven
free parameters ($\Delta x_0$, $\Delta y_0$, PA,
$v_{\rm LSR}$, $M_\star$, $z_0$, and $\psi$)
obtained from the \texttt{EDDY} fit to the
$^{12}$CO ($J{=}2$--1) first-moment map.
{The joint distributions reveal a strong anticorrelation
between the emitting-surface parameters $z_0$ and $\psi$, but no correlation is seen for the offsets $\Delta x_0$, $\Delta y_0$ that define the dynamical center.}

\subsection{Residual velocity field from the kinematic model}
\label{app:eddy_residuals}

To assess whether systematic departures from the adopted Keplerian model could
affect the inferred dynamical center, we computed the residual velocity field
obtained by subtracting the best-fit \texttt{EDDY} model from the observed
$^{12}$CO ($J{=}2$--1) first-moment map.
{Similar residual velocity fields have been used to identify departures
from smooth Keplerian rotation in protoplanetary disks
\citep[e.g.,][]{Teague_ea_2018b}. These can arise from variations in the gas pressure
structure, temperature, density, or CO emitting surface, and therefore need not correspond uniquely to a localized
dynamical perturbation.}

\begin{figure}[t]
\centering
\includegraphics[width=0.75\textwidth]
{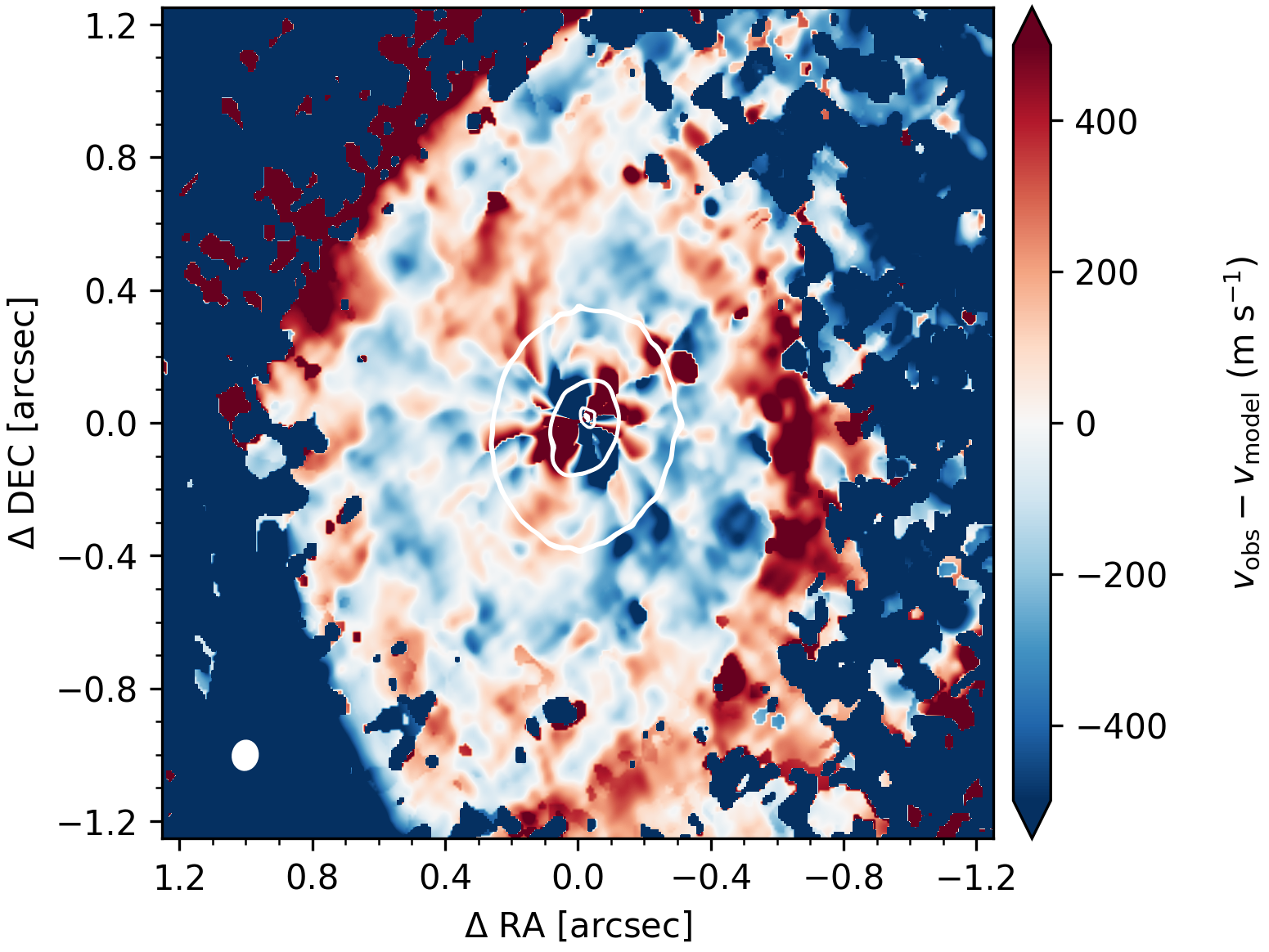}
\caption{
Residual velocity field, $v_{\rm obs}-v_{\rm model}$, obtained by subtracting
the best-fit \texttt{EDDY} Keplerian model from the observed $^{12}$CO
($J{=}2$--1) first-moment map. White contours show the Band~6 continuum
emission at 4, 5, and 6$\sigma$, where $\sigma$ is the continuum rms measured
in an emission-free annulus. The small central contour marks the compact
cavity source, while the larger contours trace the outer dust ring.
{The residual field contains red- and blueshifted structure in the
central region and broader residuals at larger radii. Residuals are present near the position of the compact continuum source; however, this region lies inside the inner radius excluded from the kinematic fit and is affected by beam smearing and unresolved velocity gradients. We therefore do not interpret
the central residuals as a robust detection of a localized kinematic perturbation.}
The ellipse in the lower-right corner indicates the synthesized beam.
}
\label{fig:eddy_residuals}
\end{figure}

Figure~\ref{fig:eddy_residuals} shows the resulting residual map together with
the Band~6 continuum contours. {This map contains both red- and blue-shifted structure in the
central region, as well as broader residuals at larger radii. The residuals
do not show a simple, coherent pattern centered on the fitted dynamical center
that would suggest that the inferred center is dominated by a global mismatch
between the data and the adopted rotation model. Some of the larger-scale
residual structure may instead reflect departures from the axisymmetric disk
geometry assumed by the model, including azimuthal variations and other
non-axisymmetric features previously reported in UX~Tau~A
\citep{Menard2020,Garufi2024}.}

{Near the position of
the compact continuum source there are significant red- and blue-shift residuals. However, the source lies inside the region
excluded from the kinematic fit, where beam smearing and unresolved velocity
gradients become increasingly important. Given the angular and spectral
resolution of the present data, we therefore cannot robustly determine whether
these central residuals represent a localized kinematic perturbation associated
with the compact continuum source.}


\bibliography{bibliography}{}
\bibliographystyle{aasjournal}

\end{document}